\documentclass[10pt,conference]{IEEEtran} 
\IEEEoverridecommandlockouts

\usepackage{comment}
\usepackage{url} 
\usepackage{tikz}
\usetikzlibrary{arrows.meta, positioning, shapes.geometric, fit, backgrounds}
\usepackage{cite}
\usepackage{ulem}
\usepackage{amsmath,amssymb,amsfonts}
\usepackage{algorithmic}
\usepackage{graphicx}
\usepackage{textcomp}
\usepackage{xcolor}
\usepackage{array,tabularx,booktabs} %
\usepackage{colortbl} %
\usepackage[most]{tcolorbox} %
\def\BibTeX{{\rm B\kern-.05em{\sc i\kern-.025em b}\kern-.08em
    T\kern-.1667em\lower.7ex\hbox{E}\kern-.125emX}}
\usepackage{float}

\definecolor{SEETaccent}{HTML}{3F6F6B}
\colorlet{SEETpale}{SEETaccent!12}
\begin{document}

\author{\IEEEauthorblockN{1\textsuperscript{st} Vinicius F. Gon\c{c}alves}
\IEEEauthorblockA{\textit{FACOM} \\
\textit{UFMS}\\
Campo Grande, Brazil \\
goncalves.feitosa@ufms.br}

\and

\IEEEauthorblockN{2\textsuperscript{nd} Lourdes O. Igarashi}
\IEEEauthorblockA{\textit{FACOM} \\
\textit{UFMS}\\
Campo Grande, Brazil \\
lourdes.oshiro@ufms.br}

\and

\IEEEauthorblockN{3\textsuperscript{rd} Guilherme F. Silva}
\IEEEauthorblockA{\textit{FACOM} \\
\textit{UFMS}\\
Campo Grande, Brazil \\
guilherme-facco@ufms.br}

\and

\IEEEauthorblockN{4\textsuperscript{th} João P. Teixeira}
\IEEEauthorblockA{\textit{FACOM} \\
\textit{UFMS}\\
Campo Grande, Brazil \\
teixeira.santo@ufms.br}

\and

\IEEEauthorblockN{5\textsuperscript{th} Patr\'{i}cia G. F. Matsubara}
\IEEEauthorblockA{\textit{FACOM} \\
\textit{UFMS}\\
Campo Grande, Brazil \\
patricia.gomes@ufms.br}
}

\title{Judging the Work and the Measure: How Capstone Project Teams Reason with Productivity Data}

\definecolor{evidenceTeal}{HTML}{3F6F6B}

\newtcolorbox{studentquote}[1]{
  enhanced,
  breakable,
  frame hidden,
  colback=white,
  borderline west={1.5pt}{0pt}{evidenceTeal},
  boxsep=0pt,
  left=0.7em,
  right=0pt,
  top=2pt,
  bottom=2pt,
  before skip=4pt,
  after skip=5pt,
  sharp corners,
  fontupper=\itshape,
  before upper={},
  after upper={\hspace{0.25em}\normalfont(#1)}
}

\maketitle

\begin{abstract}

\textbf{Context:} Repository activity and self-reports provide partial views of software productivity. Because developer productivity is multidimensional and contextual, such data require interpretation. Yet little is known about how capstone students engage with productivity data from their own projects.

\textbf{Objective:} We investigate how capstone project teams interpret, evaluate, and respond to multidimensional productivity data across sprints.

\textbf{Method:} Throughout one semester, students completed a SPACE-based survey after each sprint. We combined survey responses with GitHub activity indicators into team-level reports discussed with nine teams (53 students) in facilitated reflection sessions. We analyzed session transcripts and complementary open-ended survey responses using thematic analysis.

\textbf{Results:} Students interpreted scores through sprint events, previous sprints, and contextual conditions. They also questioned whether indicators adequately represented their engineering work, what should count as productive work, and whether score changes necessarily implied improvement or deterioration. Reflection sometimes informed modest adjustments through existing team practices, but attribution to the reports was limited. In a few episodes, visible measures shaped behavior, while students described changes in generative AI use under delivery pressure.

\textbf{Conclusions:} Productivity data supported reflection both on team practices and on how productivity itself was represented. We distinguish these as learning through productivity data and learning about productivity. Their educational value therefore lies less in telling students whether they were productive than in providing representations of their work to interpret and question. In capstone courses, such data should primarily support facilitated reflection and discussion rather than evaluation.

\end{abstract}


\section{Introduction}
\label{sec:introduction}

Productivity is a longstanding concern in software engineering (SE) research and practice \cite{b14,b15}. Software engineers spend much of their professional lives surrounded by claims about it. A process change is expected to reduce delays \cite{b16}, and a generative AI assistant promises to accelerate development \cite{b35}. Managers, in turn, must consider a broader perspective: Is the team actually progressing? Have gains in speed come at a cost elsewhere? In each case, productivity is invoked to describe, compare, and guide decisions about work. Yet translating these everyday claims into sound judgments is rarely straightforward, because developer productivity is complex, contextual, and multidimensional \cite{b10,b11,b12}. Different indicators capture partial aspects of work, and gains in one dimension---such as delivery speed or repository activity---may coexist with declines in quality, collaboration, or well-being \cite{b1,b2}. Beyond reading indicators, reasoning about productivity requires understanding what they represent, what they omit, and how context shapes their meaning. This makes interpreting productivity data as important as collecting them.

As future practitioners will work under productivity expectations and data-driven decision-making, SE education should prepare them to reason critically about what productivity data represent. Capstone projects offer a particularly rich setting in which this capability can be exercised and examined, as they connect academic learning with realistic SE practice \cite{b21}, exposing students to real customers and professional project conditions \cite{b23}. This professional realism coexists with an explicit educational purpose. Students are not only producing software, but also learning technologies, roles, and collaborative practices through the project \cite{b22}. In this context, not all valuable work leaves traces in project repositories. Activities such as exploring an unfamiliar tool or supporting a teammate contribute to both project delivery and student learning, yet may produce few visible artifacts. Thus, working with multidimensional productivity data from their own projects serves a dual purpose \cite{b13}. It can support reflection on how the team works while helping students examine productivity itself: what counts as productive work, how it can be represented, and where those representations fall short.

However, repository and process data have traditionally been used in capstone projects to assess individual contributions \cite{b4} and examine how students enact development practices \cite{b24}. There is little prior work focusing on productivity assessments. A case study investigated how professors and students conceptualize it, without collecting productivity data to provide learning opportunities about the concept to participating students \cite{b13}. It remains unclear what happens when multidimensional productivity data are collected across sprints and repeatedly fed back to student' teams for reflection. For isntance, research on learning analytics dashboards shows that making data visible does not automatically make them educationally useful \cite{b3}. So just presenting students with data might not be enough. Effective feedback requires learners to make sense of information and act on it \cite{b6}, while data are interpreted in relation to students' own experiences \cite{b8}. A drop in repository activity or a low communication score, for instance, requires students to judge whether the measure reflects a process problem, work conducted outside the repository, or a shift in team coordination. 

In this paper, we investigate how SE capstone teams engage with multidimensional productivity data from their own projects across an academic semester (nine teams, 53 students, four sprints, three facilitated sessions). After each sprint, students completed a productivity self-perception survey whose responses were combined with GitHub-derived activity indicators into team-level reports. Each report was discussed with the team in a facilitated feedback session, in which students articulated how they interpreted and evaluated the data. By analyzing the transcripts of these sessions alongside the survey responses the same students had written independently before them, we address the following research question:

\begin{itemize}
  \item \textbf{RQ.} How do software engineering capstone teams interpret, evaluate, and respond to multidimensional productivity data from their own projects?
\end{itemize}

Our analysis shows that multidimensional productivity data supported two forms of reflection. Students used the shared reports to reason about their team practices, and the representations through which their work was made visible. Five themes in our data represent different aspects of this reasoning. Teams reflected to made the productivity data understandable, questioned what the indicators captured, and considered what, if anything, should follow from them. In a few episodes, visible measures also became part of the environment to which students responded, while delivery pressure shaped their use of generative AI. Some students further projected this evaluative repertoire into future professional roles. We name these two forms learning \textit{through} productivity data and learning \textit{about} productivity, and offer lessons learned for using such data reflectively in SE education. This last learning is likely the most valuable for students. It was the main goal of the productivity system we implemented in our capstone projects.

\section{Background and Related Work}

\subsection{Developer Productivity: Multidimensionality and Partial Measurement}

A central premise in the literature about developer productivity is that it cannot be adequately represented by a single metric or dimension \cite{b1}. The SPACE framework divides the concept into five complementary dimensions \cite{b2}: Satisfaction and Well-being, Performance, Activity, Communication and Collaboration, and Efficiency and Flow. SPACE also recommends combining system-derived metrics with self-reported ones, as each of them captures aspects of work the other misses \cite{b2}. Even combined, however, surveys and metrics remain partial representations of the construct they approximate. Kaner and Bond \cite{b20} caution that software metrics require careful interpretation of what they actually measure.

In industry, there is a growing movement towards a human-centered approach to productivity measurement \cite{b10}, including interventions that repeatedly share such information to teams to support reflection \cite{b9}. In capstone projects, however, interpretation occurs in an educational setting where students are simultaneously performing and learning the engineering practices the indicators are meant to reflect. The next subsection turns to this setting.

\subsection{Developer Productivity and Process Data in Capstone Projects}

Capstone projects are designed so that students apply theoretical knowledge in SE practice, dealing with planning, coordination, teamwork, clients, and project-specific constraints \cite{b21}. Although these environments should not be treated as faithful previews of industry practice, they expose students to technical and social challenges that resemble professional work and may change how they understand such work. 

Bastarrica et al. \cite{b22} showed that students changed their assessment of the importance and difficulty of planning, negotiation, and teamwork, after participating in capstone projects. Paasivaara et al. \cite{b23} similarly found changes in how students valued communication, collaboration, and testing. Capstone projects therefore provide not only opportunities to perform SE practices, but also opportunities to reconsider which activities are relevant to moving the work forward.

In this kind project, researchers usually use multiple data sources to make practices and contributions observable. Matthies et al. \cite{b24} combined surveys, tutor assessments, and artifact-derived indicators to examine the adoption of Scrum practices. Subsequent studies used development artifacts to assess teaching efforts \cite{b25} and compared students' perceptions with project data \cite{b26}. Hundhausen et al. \cite{b4} integrated GitHub, chat, and peer-evaluation data to assess individual contributions. Ramin et al. \cite{b27} further showed that contributions in Scrum teams extend beyond code changes, reinforcing that repository traces provide only a partial view of student work. Process metrics have also been shared with student teams as feedback to support adjustments in their development practices \cite{b28}.

These studies, however, use data primarily to assess practice adoption, individual contribution, or team behavior, rather than to examine how students themselves interpret and reflect on productivity data from their own projects. Gonçalves et al. \cite{b13} investigated how professors and students in a capstone program understood productivity, identifying perspectives related to the SPACE dimensions and educational factors such as learning, engagement, and contextual constraints. However, they did not collect productivity data from the teams' projects or report such data to students across sprints for interpretation and reflection. This leaves open how students interpret, evaluate, and respond to repeatedly shared multidimensional productivity data from their own work. The next section describes our approach to do exactly that.

\section{Productivity Measurement Approach}
\label{productivity-measurement-approach}

To support reflection on productivity from multiple perspectives, we combined students' self-perceptions with activity indicators extracted from their GitHub repositories. Our approach was informed by the SPACE framework \cite{b2}. We briefly describe the resulting measurement approach in this section to provide context for the study. Rather than developing or validating a comprehensive productivity measurement system, our goal was to provide students with multidimensional data that could serve as a starting point for reflection, interpretation, and critical discussion. %
We organized the resulting productivity data into team productivity reports to support discussions during feedback sessions. Table~\ref{tab:space-instruments} presents examples of survey questions and GitHub activity indicators associated with each SPACE dimension, including their definitions. The following subsections describe both sources of data in detail.

\begingroup

\newcommand{\SEETdim}[2]{%
  \textcolor{SEETaccent}{\textbf{#1}} \hfill \textcolor{SEETaccent!75}{\scriptsize\textbf{#2}}%
}
\newcommand{\sbadge}{%
  \colorbox{SEETaccent}{\textcolor{white}{\textbf{\tiny SURVEY}}}\kern3pt%
}
\newcommand{\ghbadge}[1]{%
  \colorbox{SEETpale}{\textcolor{SEETaccent}{\textbf{\tiny GH: #1}}}\kern2pt%
}

\begin{table}[!t]
  \caption{Examples of survey questions and GitHub activity indicators associated with SPACE dimensions.}
  \label{tab:space-instruments}
  \vspace{2pt}
  \centering
  \footnotesize
  \setlength{\tabcolsep}{5pt}
  \renewcommand{\arraystretch}{1.12}
  \arrayrulecolor{SEETaccent}
  \begin{tabularx}{\columnwidth}{>{\raggedright\arraybackslash}X}
    \toprule[0.8pt]
    \rowcolor{SEETaccent}
    \textcolor{white}{\textbf{SPACE dimensions, survey items, and GitHub indicators}} \\
    \midrule[0.4pt]

    \rowcolor{SEETpale}
    \SEETdim{Satisfaction and Well-being}{Survey only} \\
    \sbadge \textit{``To what extent did you feel frustrated or discouraged when performing your project activities during this sprint?''} \\
    \midrule[0.3pt]

    \rowcolor{SEETpale}
    \SEETdim{Performance}{Survey + 1 GitHub indicator} \\
    \sbadge \textit{``How would you rate the quality of your work when completing assigned tasks during this sprint?''} \par\vspace{1.5pt}
    \ghbadge{TPRT} \textbf{(Test PRs):} Number of merged PRs involving changes to tests, identified through labels or test files. An indirect proxy for investment in automated testing. \\
    \midrule[0.3pt]

    \rowcolor{SEETpale}
    \SEETdim{Activity}{5 GitHub indicators} \\
    \ghbadge{CPI} \textbf{(Commits per Iteration):} Total commits across branches, without duplication by SHA; 
    \ghbadge{LOC $\Delta$} \textbf{(Lines Added/Deleted):} Net number of lines added minus lines deleted; 
    \ghbadge{DCG} \textbf{(Commit Distribution):} Number of commits per day; 
    \ghbadge{AD} \textbf{(Active Days):} Number of distinct days with at least one commit per contributor; 
    \ghbadge{Commits/Contributor:} Number of commits attributed to each contributor. \\
    \midrule[0.3pt]

    \rowcolor{SEETpale}
    \SEETdim{Communication and Collaboration}{Survey + 2 GitHub indicators} \\
    \sbadge \textit{``Communication among team members was frequent during the sprint.''} \par\vspace{1.5pt}
    \ghbadge{NRC} \textbf{(Number of Code Reviews):} Total reviews, excluding self-reviews and bots; 
    \ghbadge{TPR} \textbf{(Review Participation Rate):} Percentage of collaborators who performed reviews, calculated from unique reviewers. \\
    \midrule[0.3pt]

    \rowcolor{SEETpale}
    \SEETdim{Efficiency and Flow}{Survey + 1 GitHub indicator} \\
    \sbadge \textit{``How often were you able to maintain focus on tasks without interruptions during this sprint?''} \par\vspace{1.5pt}
    \ghbadge{LR} \textbf{(Review Latency):} Average time in days between opening a pull request and its first review. \\

    \bottomrule[0.8pt]
  \end{tabularx}
  \vspace{-3mm}
\end{table}
\endgroup
\arrayrulecolor{black}

\subsection{Productivity Self-Perception Survey}

For each sprint, students completed a Google Forms survey designed around the SPACE dimensions. \textbf{Closed-ended} questions captured their perceptions of satisfaction, frustration, communication, fulfillment of commitments, work quality, blockers, among other things. \textbf{Open-ended} questions allowed students to elaborate on their experiences, report communication difficulties, and highlight productivity-related issues not covered by the structured questions One example is: ``What difficulties did the team face in terms of communication?''. These qualitative responses complemented the closed-ended results in the team productivity reports.

\subsection{GitHub Activity Indicators}
To complement the self-perceptions of the students, we collected activity records from the teams' GitHub repositories via the GitHub API, considering the start and end dates of each sprint. These indicators provided quantitative information on development activities, individual contributions, and code review practices (Table~\ref{tab:space-instruments}). %
One example of these metrics is the \textbf{TPRT (Test PRs):} the number of merged pull requests (PRs) involving test-related changes.

\subsection{Productivity Reports for Feedback Sessions}

Before each feedback session, researchers prepared team reports in a Streamlit\footnote{\texttt{https://streamlit.io}} application with survey results and GitHub activity indicators. Each report showed the overall survey score, participation rates, SPACE dimension scores and their evolution across available sprints, and comparisons with the average results of other teams in the same sprint, with the highest- and lowest-scoring survey items highlighted as perceived strengths and areas for attention. Reports were intended to support contextual interpretation rather than team rankings or individual evaluation. 

\section{Methodology}
\label{sec:methodology}

\begin{figure}[!htpb]
    \centering
    \includegraphics[
        width=0.6\columnwidth,
        keepaspectratio
    ]{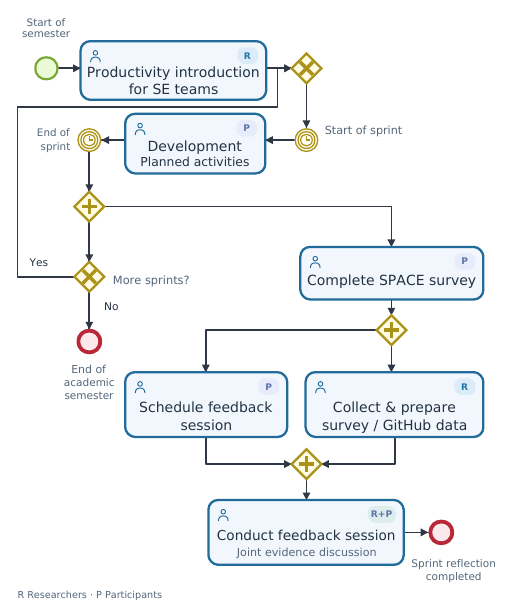}
    \vspace{-2.5mm}
    \caption{Productivity reflection process during the first semester of 2026.}
    \label{fig:productivity-reflection}
    \vspace{-4mm}
\end{figure}

We conducted a qualitative longitudinal study during the first academic semester of 2026 (2026.1), incorporating a recurring productivity reflection process into project development to track how students described their productivity, contextualized their perceptions, and reported changes in work practices throughout the projects. Figure~\ref{fig:productivity-reflection} presents the process and the activities of the researchers and participants.

The process began with an introductory session on productivity in SE teams, held at the beginning of the semester. This session introduced the concept of productivity, the dimensions considered in the study, and how the information would be collected, analyzed, and discussed, aiming to establish a shared understanding of productivity and prepare students to interpret the data presented throughout the semester. At the end of each sprint, students were invited and encouraged to voluntarily complete the SPACE-based productivity self-perception survey, and project managers then scheduled feedback sessions, while researchers prepared the productivity reports. The reflection process ran in parallel with project development, and subsequent sprints proceeded independently of research participation. The process covered all four sprints of the semester, with feedback sessions addressing Sprint~0, Sprint~1, and, jointly, Sprints~2 and~3 (discussed in a single session to encourage students' participation in completing the research cycle before the end of academic activities).

\subsection{Case Description}
This study was conducted within the capstone project of an undergraduate Software Engineering program. The capstone runs over the final two semesters of the course, after students have finished the coursework that builds their software engineering foundations. Students are expected to work about 16 hours per week, or roughly 240 hours per semester. They apply the knowledge acquired throughout the program to develop software for real clients from the external community, with new or ongoing projects selected by the capstone organizing committee to connect academic training with social demands. The organizing committee forms approximately nine teams of five to six students each, based on the students' preferred project roles while seeking to diversify their experiences throughout the two semesters—avoiding repeated teammates, faculty advisors, and projects, thereby encouraging students to step outside their comfort zones. Projects are conducted using agile development practices organized into four iterative sprints over four months. Each team works independently, coordinating client requirements, role responsibilities, and all development activities. The faculty advisor acts mainly as a consultant (although also responsible for assigning partial students’ grades). At the end of the semester, the client approves the project, and a technical evaluation panel of computing faculty members reviews its presentation.

\subsection{Data Collection}
Data collection covered the four months of the 2026.1 academic semester alongside the full project development cycle, without interrupting development activities or making them dependent on research participation. We invited all students to participate voluntarily. They could choose to participate in each productivity activity throughout the semester. The research was approved by the Research Ethics Committee. The participants used pseudonyms and we organized the records by team and sprint. We also anonymized all data. Participation and the data collected had no influence on academic evaluation, and faculty advisors had no access to the feedback sessions or the teams' productivity reports.

Table~\ref{tab:study-context} summarizes survey participation and feedback session attendance by team and sprint in 2026.1. Teams are represented by anonymized identifiers. Across the four sprints, we collected 131 responses to the productivity self-perception survey (representing responses received across different sprints rather than unique participants). Feedback sessions were held online, separately with each team, and lasted approximately 15 to 30 minutes. We followed a semi-structured structure. The questions invited students to: (1) discuss how the dimensions corresponded to their experiences during the sprint (e.g., \textit{``Do you believe these dimensions make sense in relation to your team's productivity during this sprint?''}); (2) comment on specific dimensions or data; (3) explore results whose explanations were unclear; and (4) identify possible changes for the next sprint. The complete guide is available in the artifact repository. The sessions were recorded with participants' consent, transcribed with the assistance of TurboScribe\footnote{\texttt{turboscribe.ai}}, and manually reviewed and anonymized. 

\begin{table}[!htpb]
    \centering
    \caption{Productivity activities attendance
    by team in 2026.1.}
    \label{tab:study-context}
    \footnotesize
    \setlength{\tabcolsep}{3pt}
    \renewcommand{\arraystretch}{1.1}

    \begin{tabular*}{\columnwidth}
        {@{\extracolsep{\fill}}lcccccccc@{}}
        \toprule
        & & \multicolumn{4}{c}{Survey}
        & \multicolumn{3}{c}{Feedback sessions} \\
        \cmidrule(lr){3-6}
        \cmidrule(lr){7-9}
        Team & $n$
        & S0 & S1 & S2 & S3
        & S0 & S1 & S2--3 \\
        \midrule
        T1 & 6 & 2 & 4 & 3 & 5 & 6 & 4 & 3 \\
        T2 & 6 & 6 & 3 & 3 & 2 & 6 & 6 & 2 \\
        T3 & 6 & 5 & 6 & 5 & 3 & 4 & 4 & 4 \\
        T4 & 6 & 0 & 6 & 3 & 6 & 0 & 6 & 4 \\
        T5 & 6 & 3 & 5 & 4 & 6 & 3 & 4 & 6 \\
        T6 & 6 & 6 & 6 & 3 & 3 & 5 & 5 & 5 \\
        T7 & 5 & 2 & 4 & 2 & 2 & 5 & 0 & 2 \\
        T8 & 6 & 5 & 3 & 5 & 2 & 5 & 4 & 3 \\
        T9 & 6 & 0 & 4 & 3 & 1 & 0 & 6 & 0 \\
        \midrule
        \textbf{Total} & \textbf{53}
        & \textbf{29} & \textbf{41} & \textbf{31} & \textbf{30}
        & \textbf{34} & \textbf{39} & \textbf{29} \\
        \bottomrule
    \end{tabular*}

    \vspace{4pt}
    \begin{minipage}{\columnwidth}
        \footnotesize
        \textit{Note.} $n$: team size; S: sprint.
        Survey counts indicate the number of respondents.
        Feedback counts indicate attendance, including students
        who did not contribute verbally.
        All 53 students participated in at least one
        study activity.
    \end{minipage}
\end{table}

\subsection{Data Analysis}
We conducted an inductive thematic analysis \cite{b34} of transcripts of the feedback sessions, which provided direct evidence of how students interpreted and discussed the productivity reports. We also analyzed the open-ended responses to the self-perception surveys, which provided complementary accounts of students' productivity experiences. Data were coded separately by teams and sprints, preserving the context without tracking individual participants or assuming that each account represented a perception that the entire team shares.

Four researchers participated in the analysis. Each team was assigned to a pair of researchers, whose composition varied across teams where possible. Both researchers in a pair independently read and coded the data assigned to them, and met later for consensus meetings. The codes were recorded in a codebook and linked to their original excerpts, teams, and sprints to maintain traceability. Subsequently, each researcher proposed themes and subthemes based on the codes, which were finalized through joint discussion among the research team and organized into a thematic map.

\section{Results}

In this section, we present how capstone students made sense of and responded to multidimensional productivity data returned to their teams throughout the semester. The thematic analysis yielded five themes, which Table \ref{tab:temas-codigos} shows. Students first made the data readable (Section~\ref{making}), then questioned how well the measures represented their work (Section~\ref{contesting}), reflected on and sometimes adjusted their practices (Section~\ref{adjustment}), changed their behavior around what was being measured in a few episodes (Section~\ref{behavior}), and articulated lessons they would carry forward (Section~\ref{takeaways}).

\begingroup

\newcommand{\SEETtheme}[2]{%
  \textcolor{SEETaccent}{\textbf{#1}} \hfill \textcolor{SEETaccent!70}{\scriptsize\textbf{#2}}%
}
\newcommand{\cbadge}[1]{%
  \colorbox{SEETpale}{\textcolor{SEETaccent}{\textbf{\tiny #1}}}\kern2pt%
}

\begin{table}[!htpb]
  \caption{Themes and corresponding codes identified in the analysis of feedback sessions.}
  \label{tab:temas-codigos}
  \vspace{2pt}
  \centering
  \footnotesize
  \setlength{\tabcolsep}{5pt}
  \renewcommand{\arraystretch}{1.15}
  \arrayrulecolor{SEETaccent}
  \begin{tabularx}{\columnwidth}{>{\raggedright\arraybackslash}X}
    \toprule[0.8pt]
    \rowcolor{SEETaccent}
    \textcolor{white}{\textbf{Themes and corresponding codes}} \\
    \midrule[0.4pt]

    \rowcolor{SEETpale}
    \SEETtheme{1. Making the data readable}{5 codes} \\
    \cbadge{1.1}Requests to explain dimensions, computation and items; 
    \cbadge{1.2}Lived experience confirms and contextualizes the indicator; 
    \cbadge{1.3}Comparison with previous sprints, baselines and other teams; 
    \cbadge{1.4}Explaining variation through concrete sprint episodes; 
    \cbadge{1.5}External context and fatigue as a reading key. \\
    \midrule[0.3pt]

    \rowcolor{SEETpale}
    \SEETtheme{2. Contesting the measure \& redefining productivity}{6 codes} \\
    \cbadge{2.1}Divergence between indicator and lived experience; 
    \cbadge{2.2}Unexpected result prompts doubt about own survey answers; 
    \cbadge{2.3}Questioning how the metric was operationalized; 
    \cbadge{2.4}Activity is not value: what should count; 
    \cbadge{2.5}Acknowledging trade-offs between dimensions;
    \cbadge{2.6}GenAI shifts the meaning of activity, delivery and experience. \\
    \midrule[0.3pt]

    \rowcolor{SEETpale}
    \SEETtheme{3. From diagnosis to adjustment, and its limits}{5 codes} \\
    \cbadge{3.1}The report surfaces perceptions team conversations do not; 
    \cbadge{3.2}Identifying and prioritizing improvement points; 
    \cbadge{3.3}Concrete change reported after a previous session; 
    \cbadge{3.4}Indirect influence mediated by ceremonies and timing; 
    \cbadge{3.5}Limits: reflection that does not become action. \\
    \midrule[0.3pt]

    \rowcolor{SEETpale}
    \SEETtheme{4. Changing behavior around the measure}{3 codes} \\
    \cbadge{4.1}Adapting behavior to the observed metric; 
    \cbadge{4.2}Using GenAI to compensate for displayed low performance; 
    \cbadge{4.3}Delivery and competitive pressure pushing GenAI use. \\
    \midrule[0.3pt]

    \rowcolor{SEETpale}
    \SEETtheme{5. What students take forward}{2 codes} \\
    \cbadge{5.1}Lessons and adjustments for the next cycle; 
    \cbadge{5.2}Projecting productivity data into professional roles. \\

    \bottomrule[0.8pt]
  \end{tabularx}
\end{table}
\endgroup
\arrayrulecolor{black}

\subsection{Making the Data Readable}
\label{making}

Students made productivity data readable through an active interpretive process. We identified this theme in eight of the nine teams' answers. When exposed to productivity reports, some students first needed to understand what the data meant, whereas others immediately tested whether it corresponded to the sprint they had experienced. In the following paragraphs, we report how the students did this.

\textbf{Requests to explain dimensions, computation and items.} In the first feedback sessions, some students could not evaluate a result before understanding what the underlying dimension represented. In T3, the interpretation of Efficiency and Flow was constructed through the conversation itself.
\begin{studentquote}{T3-P1, SP0}
\textbf{T3-P1:} ``I think efficiency and flow, if I am not mistaken, is the lowest score. I did not fully understand what it actually refers to or what flow means. If you could explain it, [...], what it is about, so I can tell whether it really matches our experience.''

\textbf{Researcher 1:} ``This dimension is [...] closely related to whether the team can work without interruptions, whether someone can enter a focused state to complete a task and whether, at the system level, they encounter many blockers.''

\textbf{T3-P1:} ``I see. Then I think it does make sense for that score to be somewhat lower.''

\end{studentquote}
The sequence shows that clarification was not merely a prerequisite for reading the report. It became part of a collective interpretation. The facilitator made the dimension intelligible, one student reconsidered the result, and another connected that interpretation to an event the team had experienced. Questions were not restricted to the meaning of the SPACE dimensions. Students also asked how activity indicators were produced.
\begin{studentquote}{T2-P1, SP0}
``So how is this calculated? [...] Oh, can you tell how many issues were created?''
\end{studentquote}

\textbf{Lived experience confirms and contextualizes the indicator.} When the data was already intelligible, students read it through their own sprint. Asked whether the Sprint~1 report represented the team's productivity, T4-P1 did not justify the answer through the score itself. The student returned to what the team had actually delivered.
\begin{studentquote}{T4-P1, SP1}
``I think it reflected Sprint 1 quite well. We did very well in relation to our goals and the result we achieved. [...] we had two goals, we completed both, plus two more that had been brought forward from the next sprint.''
\end{studentquote}
This shift from score to delivery meant that students treated productivity data as something to be interpreted against practice, not as a conclusion about it.

\textbf{Comparison with previous sprints, baselines and other teams.} Correspondence with lived experience did not always make an isolated score interpretable. Students also sought a reference against which the result could be judged. When this reference was lacking, interpreting the data was challenging. This was common in the first sprint:
\begin{studentquote}{T2-P1, SP0} 
``I think we need either an analysis of historical data for this to make sense, or a baseline, because I don't know whether a performance score of 8.3 is good. I don't know, you see? Especially since we completed all the tasks. So, for the Sprint 1 report, if [...] the performance metric has gone down, then it makes more sense.'' %
\end{studentquote}
As data accumulated across the semester, two reference frames became available to students. T3-P1 valued comparison with other teams and with the team’s own trajectory.
\begin{studentquote}{T3-P1, SP1, SPF}
\textbf{SP1:} ``I found this comparison with the other teams very interesting. It was useful to see whether everyone is moving forward [...] whether our team, compared with the others, is around the average or far below it.''

\textbf{SPF: }``Looking at these variations, I don't know whether it is common for them to be this low, but I thought the variations were small. So, to me, it suggests that the team was quite consistent during this period.''
\end{studentquote}

\textbf{Explaining variation through concrete sprint episodes.} Students also moved beyond deciding whether a result seemed reasonable and attempted to explain why it had changed. T6 provides a clear example because the underlying problem was already present in the survey before it was later used to interpret the report in the feedback session.

\begin{studentquote}{T6-P2, SPF}
\textbf{T6-P2, SPF:} ``We also need to take into account that, in Sprint 0 and especially Sprint 1, everyone ended up being blocked. In our case, the problem was Keycloak. Because of it, we could not deploy the application [...] At that point, everyone depended on the resolution of a single problem, so everyone ended up depending on everyone else. I believe that was also why more communication was necessary. After those problems were resolved, each person could work without depending on the others.''
\end{studentquote}

The report provided an occasion to turn that episode into an explanation. T6-P2 traces a chain from a single blocker to shared dependency, from dependency to communication, and from its resolution to independent work. The score did not reveal the problem. It prompted the student to reason about how the team’s dynamics had produced the number. Concrete sprint episodes also allowed students to interpret dimensions in relation to one another. Looking in retrospect, T5-P5 explained a rise in Performance only through its cost elsewhere.
\begin{studentquote}{T5-P5, SPF}
``I think we underestimated our board and somewhat underestimated the project and how we were going to handle it. That is why there was such a large drop [in Performance]. Sprint 1 reflects this the most, because we had not committed to a scope. We did not meet the goal we had set beforehand. Then, in Sprint 2, performance went up but satisfaction went down, because we really slept very few hours. We decided to pay off that debt.''
\end{studentquote}

The increase in Performance was therefore not read as an improvement in itself. Its meaning depended on the simultaneous decline in Satisfaction and Well-being. Because the report was multidimensional, students could recover a trade-off that any single score would have hidden.

\textbf{External context and fatigue as a reading key.} Not every variation could be explained through internal events. Students also mentioned circumstances largely absent from the reports, including employment, internships, and fatigue:

\begin{studentquote}{T8-P1, SPF}
``Another point is that I think most of the team works or has an internship. And, whether we like it or not, that weighs heavily. When we work during the day, we only have the evening to do [Capstone Project] work. So we simply have to do it. Depending on the situation, we even have to work on weekends. We have even met with the product owner on a weekend. So it is pretty demanding.''
\end{studentquote}

The report showed changes in productivity dimensions from one sprint to another, but not the conditions under which they occurred; students supplied them. The reports thus became interpretable when students connected scores to definitions, reference frames, experienced events and context. Once this interpretive work was done, some discussions shifted from explaining what the data meant to questioning whether it represented the work at all, which is the next theme.

\subsection{Contesting the Measure and Redefining Productivity}
\label{contesting}

Contesting the data was rarely a rejection of measurement. Students who disagreed with a result instead questioned what it represented. Their objections clustered around three questions: \textit{whether the result corresponded to their experiences}, \textit{whether their work was visible where the indicators looked}, \textit{and what should count as productive work in the first place.}

\textbf{Divergence between indicator and lived experience.} Sometimes a result conflicted with the team's own assessment. Discussing Sprint~1, T5-P5 named important problems, yet found the displayed result unexpectedly good.
\begin{studentquote}{T5-P5, SP1}
``I even think the result is an illusion. The score is [...] in the good range,  but honestly that was the sprint in which we delivered the least.''
\end{studentquote}
The student kept the metrics and rejected the result, judging it against a sprint the same student had described in the pre-session survey as \textit{``snowball of delays"} (T5-P5, survey S1). Divergence also ran the other way. T6-P4 discussed  the team’s lowest score: \textit{``even though it is the lowest score, it is not a bad score"}(T6-P4, SP0). Like in the code \textbf{lived experience confirms and contextualize the behavior}, delivery was the yardstick, but it discredited the score rather than confirmed it. 

\textbf{Unexpected result prompts doubt about own survey answers.} Disagreement could also turn toward the responses that had produced the score. In T3, a reverse-coded conflict item yielded a result nobody recognized, and the team’s first move was to reconsider how they had read it.
\begin{studentquote}{T3, SP0}
``What are the chances that, for example, we read the question too quickly and answered the opposite?''
\end{studentquote}
The students then tried to reconstruct the vote, asking one another whether anyone had actually reported conflicts. The report was not treated as external to the team: contesting the score meant auditing their own answers, either how an item had been read or what a construct had been taken to mean.

\textbf{Questioning how the metric was operationalized.} Students also reasoned about where work became visible. Documentation kept in Google Drive\footnote{\texttt{https://workspace.google.com/products/drive}} and reviews done in pairs left little trace in repository-based indicators. T3-P2 raised a different problem: a definition that counted the wrong thing. Learning how the testing indicator was computed turned a request for clarification into a challenge.
\begin{studentquote}{T3-P2, SPF}
\textbf{T3-P2:} How many pull requests necessarily change our tests, or how many go through our testing strategy?'' \textbf{Researcher 1:} How many pull requests change the tests.’’
\textbf{T3-P2:} ``Then it is very wrong.’’
\end{studentquote}
Once students understood how an indicator was produced, they could judge whether it captured the engineering activity it was meant to represent. The requests for explanation (Section \ref{making}) made contestation possible.

\textbf{Activity is not value: what should count.} In their reflection, sometimes students moved from whether an indicator captured the work to what data should represent. T8-P1 resisted a direct reading of card counts because planned work could change substantially during the sprint.
\begin{studentquote}{T8-P1, SPF}
Sometimes we plan seven cards in a sprint and finish with 38 because bugs, improvements, and other matters arise. Therefore, I do not assess only the number of cards; I consider the value delivered to the client.'' \end{studentquote}

\textbf{Acknowledging trade-offs between dimensions} Students also 
read  scores against one another, questioning whether more of an indicator was always better or whether a high score in one dimension hid a cost in another. In T3, declining Communication was not read as a deterioration but as the counterpart of growing autonomy. 

\begin{studentquote}{T3-P1, SPF}
We did not need to keep checking on each other so much. We already trusted one another and understood how each person worked. Sometimes, because of that, communication decreased.'' \end{studentquote} 

T8-P1 raised the complementary concern that higher delivery could come at a cost to well-being. 

\begin{studentquote}{T8-P1, SP1}
``Sometimes a person delivers so much that they are exhausted; delivering a lot does not necessarily mean they feel willing and energized.’’
\end{studentquote}

In both cases, students resisted a monotonic reading of productivity, treating a decline in one dimension and a rise in another as trade-offs rather than as verdicts.

\textbf{GenAI shifts the meaning of activity, delivery and experience.} Generative AI further complicated what visible activity and delivery could represent. Early in the semester, T5-P3 expected AI to raise Performance while adding \textit{``more review time than work produced by a human''} (T5-P3, SP1); by the end of the semester, the same student described a redistribution of effort. \begin{studentquote}{T5-P3, SPF} ``I think there are two sides. AI enables us to focus our effort on research: researching the library, learning how it works, and then telling AI what I need and defining what it must do. However, it reduces some of the hands-on work.’’
\end{studentquote}
The same visible delivery could therefore correspond to a different distribution of effort and a different learning experience. In a course, this matters more than in industry. The practice an indicator is meant to approximate is precisely what AI can remove, so the number may rise while what it stands for falls. How this also reshaped students’ behavior around productivity measures is examined in Section~\ref{behavior}.

Taken together, these forms of contestation show students learning to interrogate productivity data at different levels. They questioned whether their responses represented their experience, whether the data represented their work, whether what was measured was what should count, and, with generative AI in the loop, whether the same indicators still meant the same. The reports did not resolve these questions; they provided a concrete representation against which students could exercise such judgment. Whether this reflection translated into changes in practice is the subject of the next theme.

\subsection{From Diagnosis to Adjustment, and Its Limits}
\label{adjustment}

Students' accounts distinguished three moments to deal with a problem: noticing it, deciding what to do about it, and carrying out that decision. Across teams, productivity data could support each of these moments, but reflection did not necessarily progress into action.

\textbf{The report surfaces perceptions team conversations do not.} Productivity reports sometimes made differences within the team easier to discuss. T3-P1 contrasted answering the survey with talking directly to teammates.
\begin{studentquote}{T3-P1, SPF}
``One thing is for me to be talking here with my group and saying, `No, for me everything is 100\%.' Another is when we answer a questionnaire and feel freer [...] because, like it or not, it is anonymous. I think it helps us understand the other person's perspective.'' \end{studentquote} The report thus gave access not only to an aggregate score but to disagreements that peer conversation tended to smooth over, and the anonymity of the survey is what made them sayable. 

\textbf{Identifying and prioritizing improvement points.} Once a concern became visible, students could decide which one deserved attention and where to take it. In T2, the choice was made by elimination across dimensions.
\begin{studentquote}{T2-P1, SP0}
Communication had been improving, performance was good, and I know satisfaction is higher. So how could we improve flow? That becomes a question for the retrospective. [...] The dashboard can shed light on concerns we are not aware of, but there needs to be a trigger for that to happen.'' \end{studentquote} In addition, the feedback sessions did not prescribe an intervention. It let students triage among dimensions and formulate what required inquiry. Some teams routed that inquiry to a ceremony rather than resolving it in the session. T2-P1’s remark that a trigger was still needed anticipates where, in the next codes, the report’s influence was actually located.

\textbf{Concrete change reported after a previous session.} Some teams described changing practices to solve problems that reports shown. T6-P3 connected a poor result to how the team planned. \begin{studentquote}{T6-P3, SPF} ``Once I saw the result was poor and that many things were being inserted midway, I focused on the maturity of planning.’’
\end{studentquote}
The team began distinguishing planned, extra, and carried-over tasks and combined T-shirt sizing with hour estimates until, in the student’s words, the practice was standardized. In T5, T5-P1 described focusing on reviewing teammates’ work in Sprints~2 and~3 to raise the team’s flow. In T2, a two-stage planning and spike tasks were introduced to remove bottlenecks before the sprint (T2-P1, SP1). In these teams, interpretation was followed by an observable adjustment in the engineering process, with the report confirming or accelerating a concern more often than originating it.

\textbf{Indirect influence mediated by ceremonies and timing.} Students were cautious, however, about attributing such changes to the feedback session itself. T5-P5 located the report’s influence in the team’s ceremonies rather than in any decision taken during the session.
\begin{studentquote}{T5-P5, SPF}
``I do not remember any decision being guided directly by it, but indirectly, absolutely, because it occurred around the time of the ceremonies.'' \end{studentquote} The student recalled that the Sprint~1 session preceded refinement, retrospective, and review; T6-P3 likewise noted that\textit{ ``some points from the previous results were even raised in the retrospective’’} (T6-P3, SP1). The report thus entered an existing reflective cycle rather than acting as a stand-alone intervention, and its timing relative to that cycle is what gave it a path into decisions.

\textbf{Limits: reflection that does not become action.} Students also recognized that seeing a problem and acting on it were different achievements. T2-P4 found the numbers useful for reflection and left the next step open.
\begin{studentquote}{T2-P4, SP1}
``When we see these numbers, they prompt reflection. The question is how to turn that [...] into action.'' \end{studentquote}

Students were learning not only to interpret data but also what could and could not be done with it. The movement from data to improvement depended on further judgment, on the team’s practices, and on its capacity to act. The next theme examines a different response, in which the visibility of the measures began to shape behavior around them.

\subsection{Changing Behavior around the Measure}
\label{behavior}
In a few episodes, productivity data were not only interpreted or discussed; they became entangled with what students subsequently did. These cases differed in how directly behavior could be attributed to the reported measures, so we distinguish direct measurement reactivity from responses to delivery and competitive pressure.

\textbf{Adapting behavior to the observed metric.} The one clear case of direct reactivity appeared in T4. The team changed its repository practice after seeing commit-related data.
\begin{studentquote}{T4-P1, SPF}
``One thing people noticed was that they took too long to commit. They began making more commits, with smaller commits, because of the commit metric.’’
\end{studentquote}
The measure did not merely describe behavior; it shaped it. The account does not establish whether the change improved the practice, optimized the metric, or both.

\textbf{Using GenAI to compensate for displayed low performance; delivery and competitive pressure pushing GenAI use.} A less direct form appeared around GenAI. After a sprint judged below expectations, T5-P1 stated that `` I increased my use in Sprint 2 to compensate because our Sprint 1 delivery was below expectations'' (T5-P1, SP1), and by Sprint~3 described GenAI as essential to individual delivery (T5-P1, survey Sprint~3). T1-P3 tied tool use to the other teams.
\begin{studentquote}{T1-P3, SPF}
``It is meant to be a SE practice laboratory, but because of LLMs, it basically becomes a prompt engineering laboratory. [...] You want to do the best possible work in those six months. So you are not going to fall behind the other teams by refusing to use a tool like that, right?’’
\end{studentquote}
Students worked in separate teams but in a shared environment where they could see how others worked, so productivity pressure shaped not only how much they delivered but how they chose to learn and do the work. What students said they would carry from this experience into future cycles and professional roles is the subject of the final theme.

\subsection{What Students Take Forward}
 \label{takeaways}
 
 The final theme captures what students projected beyond the observed semester, along two horizons: adjustments they would carry into a next capstone project cycle and uses of productivity data in future professional roles.
 
\textbf{Lessons and adjustments for the next cycle.} Students translated episodes from the semester into lessons for similar work ahead. T2-P1 combined a practical adjustment with a reinterpretation of what the capstone was for.
 \begin{studentquote}{T2-P1, SPF}
 Now that I have experience from the first [Capstone Project], I would try not to leave all the preparation for what the evaluation panel requires until the very end. I also understood something very important: [...] is not only about deliveries, you know? It is about doing things and applying engineering to what you are doing.'' \end{studentquote} Other lessons concerned practice: revisiting inherited code earlier (T5-P5, SPF) and using the sprint-by-sprint record to reconsider \textit{``what we could have done in each sprint to improve’’ }(T3-P2, SPF). One student in a second cycle reported that the team had arrived \textit{``much better prepared’’}, attributing it partly to the first experience (T7-P1, SPF), the only case in which a next cycle was observed. What students took forward was not a single prescribed improvement but a repertoire of judgments grounded in episodes they had lived.
 
\textbf{Projecting productivity data into professional roles.} Students also imagined uses for the same data beyond the course. T3-P1 projected the reports into a managerial role.
 \begin{studentquote}{T3-P1, SPF}
 ``I think these data would be useful for a manager in industry to provide the whole team with feedback, including positive points and opportunities for improvement, such as the communication example that was presented.'' \end{studentquote} The projection carried its own caution. T3-P2 found the reports useful even if `\textit{`I were a more distant manager’’}, and in the same session warned that such a manager should be \textit{``a little cautious about relying only on this analysis’’} (T3-P2, SPF). The value students projected into professional practice came from learning to interpret, contest, and adjust to the productivity data.
 
Students did not leave the feedback cycle only with judgments about past sprints, they began to formulate how those judgments might inform future projects and roles. The study does not show whether these intentions were enacted, but it shows which lessons and uses students considered worth carrying forward.

\section{Discussion}
\label{sec:discussion}

The educational value of presenting students with multidimensional productivity data did not lie simply in making team performance visible. Rather, it lay in creating recurring occasions for students to interpret what the indicators meant in context, evaluate whether those representations adequately captured their work, and decide what, if anything, should follow from them. Below, we discuss three overarching insights that emerge across our five themes and examine their implications for software engineering education and research.

\subsection{From Visibility to Sensemaking: Why Productivity Data Do Not Speak for Themselves}
\label{subsec:disc-sensemaking}

One of our core findings is that team-level productivity reports did not function as feedback merely by being presented to students. Before teams could judge whether a score reflected their sprint, they had to clarify definitions and computations, anchor variations in concrete sprint episodes, and rely on two conditions specific to our setting (Section~\ref{making}). The recurring nature of the reports gradually turned the team's own history into an internal baseline for interpretation, while students also brought contextual conditions that productivity data could not capture. Even when this interpretive work helped teams identify and prioritize concerns, reflection did not automatically translate into process changes.

These findings align with research on learning analytics and feedback literacy showing that visual awareness alone does not guarantee educational utility \cite{b3,b7}: learners must actively make sense of information in relation to their lived experience and have opportunities to act on it \cite{b6,b8}. Our results extend this argument to multidimensional productivity data in software engineering education. Rather than simply telling students whether their teams were productive, the reports repeatedly prompted them to consider what the data represented, what they omitted, and how their meaning depended on context. In doing so, students also confronted broader questions about what counts as productive work and how productivity can be represented. In this sense, the reports became a resource for reflection within the teams' existing practices, rather than a self-contained source of feedback \cite{b29,b30}.

\subsection{A Second Object of Judgment: Learning About Productivity by Questioning Its Representation}
\label{subsec:disc-second-object}

Feedback literacy emphasizes the learner's active role in making sense of information, judging it, and using it to improve work or learning strategies \cite{b6}. Our findings reveal an additional layer when that information takes the form of productivity measures. Students judged not only their team's work, but also the representation used to judge that work. They questioned whether indicators adequately captured their engineering practices, whether changes in a score should always be read as improvement or deterioration, and, notably, whether favorable results were real. The sharpest contestation targeted a positive Sprint~1 score that one student called ``an illusion'' (Section~\ref{contesting}). The representation itself therefore became something students could examine rather than simply accept.

This distinction resonates with Argyris and Schön's account of single- and double-loop learning \cite{b32,b33}. Using productivity data to identify a concern and adjust sprint practices resembles single-loop learning, where actions change while the underlying frame remains largely intact. Questioning whether pull requests adequately represent testing, whether declining communication necessarily signals a problem, or whether greater delivery should count as improvement when accompanied by exhaustion moves closer to double-loop reflection, because the assumptions embedded in the measurement are themselves opened to inquiry. In doing so, students engaged firsthand with questions that have long concerned software measurement \cite{b1,b2,b20,b27}.

We characterize these two uses as \textit{learning through productivity data} and \textit{learning about productivity} \cite{b13}. In the former, students use productivity information to reason about and potentially adjust their work. In the latter, productivity itself becomes the object of inquiry as students examine what should count as productive work and how it can be represented. When professional uses of the data were discussed during a facilitated session, some students projected this reasoning into managerial roles (Section~\ref{takeaways}). Because this projection arose within the facilitated discussion, we do not treat it as evidence of spontaneous transfer. Instead, it illustrates how such discussions can provide opportunities to rehearse the cautious and contextual interpretation of productivity measures advocated in the software engineering literature \cite{b2,b10}.

\subsection{When Measures Enter the Learning Environment: Reactivity, GenAI, and Pedagogical Trade-offs}
\label{subsec:disc-reactivity}

At the same time, our results expose a tension in making productivity measures visible: the same visibility that allows a representation of work to be questioned also makes it part of the environment to which students respond (Section~\ref{behavior}). In one team (T4), a displayed activity indicator was enough to change repository behavior, as members began making smaller, more frequent commits because of the commit metric. Although our data do not establish whether this shift improved engineering practice, optimized the number, or both, the episode provides one concrete instance in which a displayed measure entered team behavior even though the reports had no bearing on grades \cite{b2,b20}.

A different dynamic emerged around GenAI. Tool intensification was linked by students to lagging delivery, end-of-semester pressure, and awareness of other teams' practices rather than directly to the report' scores (Sections~\ref{contesting} and~\ref{behavior}). As students observed, GenAI redistributed effort toward library research and specification while reducing manual implementation, turning the course at times into what one participant called a ``prompt engineering laboratory.'' From a delivery perspective, increased output with less manual coding may appear productive \cite{b14}. In a capstone course, however, hands-on implementation is part of what students are expected to practice. A Performance or Activity indicator can therefore move in a desirable direction even as opportunities for hands-on practice decrease. Returning productivity data in AI-assisted educational settings is thus not a neutral mirror; it exposes a tension between optimizing visible delivery and preserving the hands-on learning experience the project is meant to provide.

\subsection{Lessons learned}
\label{subsec:disc-implications}

Our findings yield four lessons learned for capstone educators and software engineering education researchers. First, \textbf{provide scaffolding to interpretation across recurring cycles rather than deploying standalone dashboards}. Because students relied on facilitator explanations, longitudinal sprint baselines, and external context to make scores readable (Section~\ref{making}), educators should not treat one-shot or self-service dashboards as sufficient reflective interventions \cite{b3}. Combining recurrent anonymous elicitation with facilitated team dialogue helps surface unspoken differences in perception and supports multidimensional interpretation.

Second, \textbf{integrate productivity feedback with existing agile ceremonies}. Because concrete process adjustments were typically enacted through retrospectives, refinement, and sprint planning rather than decided inside the feedback sessions (Section~\ref{adjustment}), educators should connect productivity reports to these existing ceremonies rather than treating data review as a stand-alone coaching track.

Third, \textbf{treat metric imperfections as pedagogical assets and keep measures separate from grading}. No combination of repository traces and surveys captures all capstone work. Yet discovering what an indicator misses, such as co-located reviews, external documentation, or work-life constraints, is how students practice critical judgment about software metrics \cite{b20}. Observing behavioral adaptation to a commit metric even under no-stakes conditions (Section~\ref{behavior}) also strengthens the case for keeping reflective productivity measures separate from grading, since attaching stakes to imperfect indicators could create incentives to optimize the measure rather than interrogate it \cite{b13}.

Fourth, \textbf{re-evaluate activity and delivery metrics in AI-assisted courses:} Instructors and researchers using repository traces or delivery counts in project courses \cite{b4,b24} should account for how generative AI can decouple visible output from the amount and nature of hands-on student effort, pairing output indicators with qualitative reflection on how development work was actually carried out.

\section{Limitations}
\label{sec:limitations}

Our data impose some limits on the interpretations we can make. Productivity reports captured selected aspects of team work, and anonymous surveys allowed us to follow teams across sprints but not individual students. Feedback sessions captured students' articulated reasoning rather than the full set of judgments they may have made privately, and facilitator questions may have influenced which issues became salient. 

Our thematic analysis also depended on researchers' interpretive judgments. We addressed this by discussing, challenging, and refining codes and themes collectively throughout the analysis. We were also cautious when students associated the reports with subsequent changes, since feedback sessions occurred alongside regular Scrum ceremonies and evolving project conditions; we therefore distinguish reported influence from direct attribution to the reports. Finally, our data come from one semester of a single capstone program, which limits transferability to other educational settings. Our claims concern the forms of reasoning and learning about productivity observed in this context rather than their prevalence across software engineering education.

\section{Conclusion}
We asked how capstone teams interpret, evaluate, and respond to multidimensional productivity data from their own projects. The data did not speak for themselves. Scores became readable only after students had clarified what the indicators meant, developed reference points across sprints, and anchored variations in what had happened in the project and around it. Once readable, the data gave students something beyond their own work to judge, namely the representation itself, and they contested favorable scores as readily as unfavorable ones. Responses were real but modest, routed through the teams’ own ceremonies and often confirming what they already suspected, while in a few episodes behavior adapted to what was measured. Presenting productivity data to students is therefore not a neutral intervention, and its educational value lies less in telling them whether they were productive than in giving them a representation of their own work to question. The more durable outcome may not be familiarity with any particular measure but the judgment required to interpret it.

\section{Artifacts Availability}
Artifacts and data are available in an online repository \cite{b36}

\section*{Acknowledgments}
GitHub Copilot\footnote{\texttt{https://github.com/features/copilot}} was used as a coding assistant to develop the tool that collected activity data from the teams' GitHub repositories. TurboScribe was used to transcribe the feedback session recordings, which were then reviewed and anonymized by the authors. ChatGPT-5.6 Sol\footnote{\texttt{https://chatgpt.com}} was used (1) to suggest alternative names for codes and themes that more accurately represented their content, and (2) to assist with quotation translation, grammatical corrections, and text refinement. After using these tools, the authors reviewed and validated the content, taking full responsibility for the data collection, analysis, and interpretation.

\end{document}